\documentclass[aps,pre,twocolumn,nofootinbib]{revtex4-1}

\usepackage{amsmath}
\usepackage{amsthm}

\usepackage{bbm,graphicx,bm,hyperref,xcolor}   

\usepackage{dutchcal}

\makeatletter
\newcommand*{\defeq}{\mathrel{\rlap{%
                     \raisebox{0.3ex}{$\m@th\cdot$}}%
                     \raisebox{-0.3ex}{$\m@th\cdot$}}%
                     =}
\makeatother
\def\ave#1{\langle #1 \rangle}
\def\ii{{\rm i}}
\def\e#1{{\rm e}^{#1}}

\def\1{\mathbbm{1}}

\def\ket#1{{| #1 \rangle}}

\def\braket#1#2{{\langle #1 | #2 \rangle}}
\def\bracket#1#2#3{{\langle #1|#2 | #3 \rangle}}

\def\dmu{{{\rm d}\mu}}

\renewcommand{\Re}{\operatorname{\mathbbm{R}e}}

\def\tit#1{{\em #1},}

\def\S{{Szeg\H{o} }}
\def\C{{Carath\' eodory }}
\def\V{{Verblunsky }}
\def\D{\mathbbm{D}}

\usepackage{calc,mathdots}
\newcommand{\WidestEntry}{$C_1$}%
\newcommand{\SetToWidest}[1]{\makebox[\widthof{\WidestEntry}]{$#1$}}%

\usepackage{booktabs}
\usepackage{multirow}
\AtBeginDocument{
\heavyrulewidth=.08em
\lightrulewidth=.05em
\cmidrulewidth=.03em
\belowrulesep=.65ex
\belowbottomsep=0pt
\aboverulesep=.4ex
\abovetopsep=0pt
\cmidrulesep=\doublerulesep
\cmidrulekern=.5em
\defaultaddspace=.5em
}

\begin{document}

\title{Exponentially relaxing systems with single Ruelle-Pollicott resonance}




\author{Marko \v Znidari\v c}
\affiliation{Physics Department, Faculty of Mathematics and Physics, University of Ljubljana, 1000 Ljubljana, Slovenia}

\date{\today}

\begin{abstract}
  We study unitary propagators for which correlations decay exponentially and one has a single Ruelle-Pollicott resonance. While correlations can be computed explicitly by construction, we also obtain exact form of \V coefficients specifying all such unitaries in their CMV matrix form. Physics of all such systems depends on only two parameters, one is the value of the resonance and the other is the asymptotic decay rate of \V coefficients, also dictating the decay of correlations in the incorrect thermodynamic limit of first sending time to infinity. Slightly perturbing those propagators one immediately gets an infinite number of resonances and we derive their asymptotic form. Exact solution allows us to understand why the eigenvalues of the truncated CMV propagator are not equal to Ruelle-Pollicott resonances. The reason are infinities that pop-up when dealing with finite dimensional approximation of infinite dimensional operators. The remedy is to transform the CMV propagator to a binormal basis in which it is tridiagonal and the truncation is well behaved.
\end{abstract}




\maketitle

\section{Introduction}




Time dependent correlation functions $\ave{B A(t)}$, where $A(t)={\cal U}^\dagger(t)A{\cal U}(t)$, are of clear theoretical and experimental importance. Evolution of selfadjoint operators $A(t)$ (observables) in time is unitary (both in quantum and classical physics~\cite{Braun}), and can be formally written as $A(t)=U(t) A(0)$, where $U(t)$ is a linear unitary operator propagator defined by $U(t) A :={\cal U}^\dagger(t)A{\cal U}(t)$. Focusing on autocorrelations, $B=A$, they can be written as $C(t)=\ave{A U(t) A}$, and in the case of discrete time where $U(t)=U^t$ (e.g., in time-periodic quantum circuits) simply as
\begin{equation}
  C(t)=\bracket{0}{U^t}{0},
  \label{eq:moments}
\end{equation}
where we have denoted by $\ket{0}$ the reference vector in the space of operators corresponding to the operator of choice $A$. In chaotic systems without any conservation laws (that could slow down dynamics) we expect that such correlation functions decay at large times exponentially as $\sim \lambda^t$ (relaxation implies $|\lambda|<1$). One can, in fact, in general have a linear combination of different exponential decays,
\begin{equation}
  C(t)=\sum_{k=1}^m g_k \lambda_k^t,
\end{equation}
where $g_k$ are weights that will depend on $A$, while $\lambda_k$ are called Ruelle-Pollicott (RP) resonances~\cite{Ruelle86,Pollicott85} in chaos and dynamical systems community. The above mentioned $\lambda$ is simply the largest $\lambda_1$ among the RP resonances. Looking at Eq.~(\ref{eq:moments}) it might seem that $\lambda_k$ are simply eigenvalues of $U$, however, this is not the case. $U$ is unitary with its spectrum being on the unit circle -- the relaxation of suitable observables $A$ arises only due to a delicate superposition of exponentially many unimodular spectral contribution, and extracting RP resonances directly from $U$ is highly nontrivial. The RP program is, in fact, precisely about how to do that.

One approach, that is useful also outside of relaxing systems, is the so-called truncated operator method~\cite{Prosen,RP24}, for a more extensive list of recent works see e.g. references mentioned in Ref.~\cite{kolmogorov}. In a nutshell, one has to construct the truncated propagator $U_N$, being of size $N$, whose eigenvalues are then in the limit $N \to \infty$ equal to RP resonances. However, in a recent paper~\cite{CMV} we have found that in a class of CMV matrices~\cite{cmv} the method works only partially: it does give $\lambda_1$ in so-called phase I (but fails to correctly predict the subleading resonances), but fails to do so in phase II. While some work-arounds were suggested~\cite{CMV}, the finding was puzzling. In the present work we provide an understanding of why this happens and how to avoid it.

We approach the problem by studying completely solvable systems, but from the physicist point of view by a rather unorthodox method. An often-used approach is to start with a microscopic prescription of dynamics, either by specifying the Hamiltonian or the propagator, and then trying to work out dynamics of observables like $C(t)$. Such top-down approach, however, can be difficult to execute. Even if one starts with formally solvable model, like an integrable one~\cite{baxter}, calculating time-dependent correlations functions is a formidable task. We use a different, bottom-up approach.

Namely, we seek systems where the behavior of $C(t)$ is simple, and then work our way up to find the corresponding unitary propagators that result in such $C(t)$. We specifically focus on $C(t)$ that have exponential decay with a single RP resonance. We analyse all such systems, showing that they are parameterized by only two parameters, one is the RP resonance $\lambda$, which gives the correlations decay in the limit $\lim_{t\to \infty}\lim_{N \to \infty}$, where $N$ is system's size (dimension of operator Hilbert space), while the 2nd parameter $\mu$ determines the decay in the reversed order of limits $\lim_{N\to \infty}\lim_{t \to \infty}$.

We will rely heavily on the theory of orthogonal polynomials on the unit circle (OPUC)~\cite{simon,golinski} because they provide a rigorous connection between correlations~\footnote{In mathematics literature $C(t)$ are called moments of the measure, whereas in physics literature moments is sometimes used for Taylor series expansion coefficients of $C(t)$ (moments of the Fourier transform of $C(t)$).} $C(t)$ in Eq.~(\ref{eq:moments}), and properties of the propagator $U$ in its ``canonical'' CMV~\cite{cmv} form. Namely, every unitary operator with a cyclic vector $\ket{0}$ can be in an appropriate CMV basis written as a neat 5-diagonal CMV unitary $U$, uniquely specified by \V coefficients $\alpha_k$, where $k$ is the basis index of $U$, and which here should be interpreted as being related to the operator support size (typically only sufficiently local $A$ are expected to relax, see Refs.~\cite{kolmogorov,CMV} for further discussion). As we will see, the parameter $\mu$ determines the asymptotic decay of \V coefficients as $\alpha_k \sim \mu^k$, whereas RP resonance determines the asymptotic decay of $C(t) \sim \lambda^t$. The two parameters $|\lambda|,|\mu| \in [0,1]$ can be tuned independently, i.e., properties of $U$ (\V coefficients) have no immediate relation to $C(t)$ (RP resonances). In fact, the two phases mentioned and observed in Ref.~\cite{CMV} for exponentially decaying \V coefficients $\alpha_k=a\cdot \mu^k$ correspond exactly to: (i) in phase I one has $|\lambda_1|>|\mu|$ and the largest RP resonance is equal to the largest eigenvalue of the truncated CMV propagator $U_N$; (ii) in phase II $|\lambda_1|<|\mu|$ eigenvalues of $U_N$ are completely unrelated to RP resonances. We note that correlations of simple form (periodic, power-law, or exponential) in the inhomogeneous transverse-field Ising model have been studied in Ref.~\cite{yeh}, and specifically Ref.~\cite{yeh26} uses OPUC techniques.

To resolve this puzzling failure of the truncated propagator $U_N$ we will need to clarify some interesting mathematical issues that arise when approximating infinite dimensional operators with their finite-dimensional representations. Namely, the eigenvalues of $U_N$ are equal to the zeroes for the OPUC polynomials $\Phi_N(z)$, which are in turn connected to determinants of Toeplitz correlation matrices. The isolated zeroes, heavily studied in mathematics where they are called Nevai-Totik points~\cite{simon,totik}, as mentioned, do not correctly give the RP resonances. In a technical level the resolution is simple. The proper way of obtaining all RP resonances is to ``rotate'' those Toeplitz matrices by $45^\circ$, expressing different orthogonal polynomials $P_n(z)$ as Hankel~\footnote{Toeplitz matrices have constant elements along diagonals, Hankel matrices along the antidiagonals (skew-diagonals). For introductory notes on Hankel operators see e.g. Ref.~\cite{kostenko}.} determinants. RP resonances are zeroes of $P_n(z)$ rather than of $\Phi_n(z)$.

\subsection{The problem}

Let us roughly describe where the problem lies. The decay of correlations can be understood in different ways, one is via the resolvent~\footnote{Known as the Green's function, we though use the name resolvent. An operator-independent formulation would be in terms of the Fredholm determinant $\det{(\1-zU)}=\exp{({\rm tr}\ln{[\1-zU]})}=\exp{(-\sum_{k=1}^\infty \frac{z^k}{k} {\rm tr}[U^k])}=\prod_k (1-\lambda_k z)$.} $R(z)$. In fact, it suffices to look at a matrix element in the reference operator $\ket{0}$, which we simply call the resolvent $R(z)$,
\begin{equation}
R(z) =\! \langle 0 | (\1\! -\! zU)^{-1} | 0 \rangle\!
=\! \sum_{t=0}^\infty \bracket{0}{(zU)^t}{0}\!=\! \sum_{t=0}^{\infty} \! C(t) z^t.
\label{eq:R}
\end{equation}
We see that $R(z)$ is a generating function of our correlations $C(t)$. Such a (moment) generating function is also called a \C function $F(z)$, defined as
\begin{equation}
  F(z)=1+2\sum_{t=1}^{\infty} C(t) z^t,\qquad R(z)=\frac{1+F(z)}{2}.
  \label{eq:FC}
\end{equation}
Analytical properties of $F(z)$, or, equivalently, of the \S function $D(z)$ (to be defined later), play an important role for the behavior of $C(t)$ as well as for $\alpha_k$. This is the reason why OPUC theory is useful for our purpose. Specifically, if we have the asymptotic decay $C(t) \asymp \lambda_1^t$, then the terms in $F(z)$ will look like $(\lambda_1 z)^t$, and will diverge for $|z\lambda_1|>1$. For readers not familiar with CMV matrices and OPUC theory we suggest Ref.~\cite{golinski} for a short overview, Ref.~\cite{simon} for a more thorough exposition, our physics perspective is summaries in Ref.~\cite{CMV}, while in Appendix~\ref{app:cmv} we summarize main results needed for our paper. In particular, Theorems in Section 7 of Ref.~\cite{simon} are relevant: the asymptotic rate of decay of \V coefficients $\lim_{k \to \infty} |\alpha_k|^{1/k}=1/R_{\rm D^{-1}}$ is equal to the inverse of the convergence radius $R_{\rm D^{-1}}$ of $1/D(z)$, while the asymptotic decay of correlations is instead $\lim_{t \to \infty}{|C(t)|^{1/t}}=1/R_{\rm D}=1/R_{\rm F}$, in-line with our non-rigorous reasoning above. The decay of $\alpha_k$ is given by the convergence radius of $1/D(z)$, i.e., zeroes of $D(z)$, while the decay of $C(t)$ by the convergence radius of $D(z)$, i.e., poles of $D(z)$.

If one has a power-law decay $\alpha_k \sim 1/k^\beta$ then correlations also decay as a power law (Proposition 7.1.1 in Ref.~\cite{simon}). The interesting case for exponential relaxation therefore seems to be exponentially decaying $\alpha_k$, for which typically $C(t)$ will also decay exponentially, or even faster than exponential decay of $\alpha_k$. Cases with exponentially decaying $\alpha_k$ have been studied in mathematics literature~\cite{totik,cantero15,simon06}, and in our recent paper~\cite{CMV}. Note that propagator with any $\alpha_k$ can be realized for propagation of majorana operators in a kicked Ising model with an inhomogeneous transverse fields~\cite{yeh,yeh26}. One can also argue~\cite{CMV} that exponential decay is on average expected in chaotic systems~\cite{kolmogorov}. For faster than exponentially decaying \V $1/D(z)$ is analytic, i.e., $D(z)$ has no zeroes, and if in addition $D(z)$ has no poles, $C(t)$ will decay with time also faster than exponentially (see Appendix~\ref{app:cmv} for more details).

RP resonances are defined in the limit of large (infinite) times and, importantly, in the limit $N \to \infty$ -- only in an infinite system can one have a true exponential relaxation. This means that in the expression for $R(z)$ (\ref{eq:R}) one has to work with an infinitely dimensional $U$. Sometimes one can indeed do that analytically, however, in most situations one has to rely on approximating $U$ with some finite matrix, for instance, with the truncated propagator $U_N$. In our case of CMV form of $U$ the truncated propagator $U_N$ is simply the upper-left block of size $N$ of an infinite unitary $U$. In short, in practice it is an almost necessity to be able to reliably use finite $U_N$ in the expansion for $R(z)$. There lies a problem though -- the truncated matrix $U_N$ is a non-normal matrix and can be badly conditioned -- its eigenvalues can be very sensitive to noise. And the CMV matrices for exponentially decaying \V are badly conditioned~\cite{CMV}. For such matrices the eigenvalues can be a poor indicator of matrix' properties~\cite{trefethen}. For exponentially decaying $\alpha_k$ most of the eigenvalues of $U_N$ form a ring of radius $\mu$ -- called the Nevai-Totik radius~\cite{simon,saaf,totik,simon06} -- that per-se tells nothing about the decay of $C(t)$ and, moreover, hides any RP resonances that might be present withing the ring. The truncation in the CMV basis is bad and will result in infinities popping up in the expansion for $R(z)$ (\ref{eq:R}). To get rid of those one has to work in a different basis, and our paper explains how to do that.

Our work also adds to the recent physics literature that uses tools and results from OPUC and CMV matrices, see Refs.~\cite{yeh,yeh26,yeh26b,trunin,CMV,gornyi}.



\subsection{The plan}

Our strategy to resolve the above issues with convergence and to find an alternative to the truncated CMV propagator is as follows. Rather than starting with $U$, i.e., \V coefficients, we start with a simple rational Schur function because it immediately gives $F(z)$, correlations $C(t)$ and RP resonances (and the measure under which the corresponding OPUC are orthogonal). Then, using the Schur algorithm, we calculate the corresponding \V coefficients, obtaining the corresponding unitary propagator $U$ in its CMV form. Once we have $U$, we calculate $\Phi_n(z)$ in a closed form, calculate their zeroes and understand why they are not equal to RP resonances. Identifying divergences due to strong reflections, we use a non-symmetric Lanczos procedure to transform $U$ to a new bi-orthogonal basis in which $U$ becomes a tridiagonal matrix $T$. Truncation of $T$ is now well behaved and zeroes of its characteristic polynomial $P_n(z)$ are exactly RP resonances. Alternatively, but equivalently to $P_n(z)$, if correlations are available, RP resonances are solutions of a generalized eigenvalue problem involving two Hankel matrices.

\section{CMV unitaries with exactly one RP resonance}

The idea is to study a system that is even simpler than those with exponential $\alpha_k$ considered in Ref.~\cite{CMV}. Namely, simple \V coefficients, like exponential, do not necessarily lead to simple $F(z)$ or OPUC. Even though one can formally express a generating function of $\Phi_n(z)$, and $F(z)$, in terms of $q$-Bessel functions, results are complicated~\cite{cantero15}.

Rather, because we are anyway not so much interested in $U$ itself but in the physics it describes, i.e., $C(t)$, we start at that end~\footnote{Surprisingly, such a bottom-up perspective is rarely used in physics, and the OPUC technology naturally lends itself to such an approach. Another case where solvable correlation functions are at the forefront are dual unitary circuits~\cite{DU}.}. The idea is to start with a simple Schur function $f(z)$ (or, equivalently, the \C function $F(z)$, or the measure $\dmu:=w(\theta){\rm d}\theta$) from which the decay of correlations, and therefore the RP resonances, can be calculated explicitly. In this way one can go from the Schur function (or the measure) to RP resonances without ever having to discuss the unitary propagator $U$, i.e., the CMV matrix associated to $f(z)$, nor its finite size truncation $U_N$. However, because our aim is to {\em understand} how the RP resonances $\lambda_j$ can be recovered from a finite truncation $U_N$ of $U$ we do want to also get a handle on that, for instance by calculating the associated OPUC $\Phi_n(z)=\det{(z-U_N)}$.

For the Schur function we take the following ansatz,
\begin{equation}
  f(z)=-\frac{A}{R-z},
  \label{eq:f}
\end{equation}
with two free parameters $R$ and $A$. The choice is motivated by the single singularity at $R$, which, as we will shortly see, results in a single RP resonance, i.e., correlation functions decay purely exponentially. We will be interested in a regime where $R>1$ and $|A| \in [0,1)$ (in order to get exponentially decaying $\alpha_n$; for $A=1$ they decay algebraically and if $R=2$ this is the example (iv) on p.86 of Ref.~\cite{simon}). The \C function (\ref{eq:FC}) is simply related to the Schur function by
\begin{equation}
F(z)=\frac{1+z f(z)}{1-zf(z)},
\end{equation}
and therefore we immediately get
\begin{equation}
  F(z) = \frac{R - (1+A)z}{R - (1-A)z}=1+2\frac{A}{R}\frac{z}{1-\lambda z},
  \label{eq:F}
\end{equation}
where $\lambda$ is the single RP resonance (leaving out redundant index in $\lambda_1$)
\begin{equation}
  \lambda=\frac{1-A}{R}.
  \label{eq:lam}
\end{equation}
Expanding $F(z)$ into a series in $z$ and comparing with Eq.~(\ref{eq:FC}) we get the exact expression for correlations
\begin{equation}
  C(t)=-\frac{A}{1-A} \lambda^t, \quad t=1,2,\ldots.
  \label{eq:Ct}
\end{equation}
We can see that we have a single RP resonance $\lambda$, which can be also alternatively read out from the convergence radius $R_{\rm F}$ of $F(z)$, i.e., location of its only pole.

That part was easy, now we want to get a handle on the OPUC $\Phi_n(z)$ and its zeroes $\Lambda_j$. Let us start by calculating the \V coefficients $\alpha_k$ that are associated to our $f(z)$, which in turn uniquely determine the corresponding unitary $U$ in its CMV form. 

\subsection{Schur iterates}

To do that one uses the Schur iteration (aka the Schur algorithm), see e.g. p.30 in Ref.~\cite{simon}, calculating a sequence of Schur functions $f_k(z)$, starting with $f_0(z)=f(z)$, from which one obtains \V coefficients as $\alpha_k=f_k(0)$ ($\alpha_k$ are also called Schur parameters, or reflection coefficients~\footnote{A 3-term recurrence for polynomials can be written in terms of $2\times 2$ transfer matrices, see e.g. Eq.~(\ref{eq:trans}), which can be interpreted as describing scattering at a layer interface.}). The forward iteration is 
\begin{equation}
  f_{k+1}=\frac{1}{z}\frac{f_{k}-\alpha_k}{1-\alpha_k^* f_{k}},
  \label{eq:ffor}
\end{equation}
where $\rho_k^2:=1-|\alpha_k|^2$, and $\alpha_k^*$ denotes the complex conjugated $\alpha_k$. The reversed iteration step is
\begin{equation}
  f_k=\frac{\alpha_k+z f_{k+1}}{1+\alpha_k^* z f_{k+1}}=\alpha_k+\frac{\rho_k^2 z}{\alpha_k^* z+\frac{1}{f_{k+1}}},
\label{eq:fk}
\end{equation}
and is useful to get an approximation to $f(z)$ from finitely many $\alpha_k$. Namely, in general all Schur iterates $f_k$ are non-zero, except if at some step $f_k(z)$ is a constant function of unit modulus, $f_k(z)=\alpha_k \in \partial \D$ ($\D =\{ z \in \mathbbm{C}: |z|<1 \}$ is the open unit disc, and $\partial \D$ the unit circle). This exactly corresponds to a finite CMV matrix that only has a finite number of nonzero $\alpha_k$ and terminates with an $\alpha_m$ that is on the unit circle. Iterating the RHS of Eq.~\ref{eq:fk} we get a nested expression for $f_0(z)$ in terms of higher $f_k(z)$, which is nothing but the continued fraction form of $f$. For instance, iterating it two times results in
\begin{equation}
  f(z)=\alpha_0+\frac{\rho_0^2 z}{\alpha_0^* z
+ \dfrac{1}{\alpha_1
+ \dfrac{\rho_1^2 z}{\alpha_1^* z
+ \dfrac{1}{f_2}}}}.
\end{equation}
Setting $f_{n+1}=0$ in such continued fraction expression (also called the Wall continued fraction) one gets an $n-$term Schur approximant $f^{(n)}$ of $f(z)$ (a rational function that is a ratio of two Wall polynomials of degree $n$). Nice thing about it is it converges uniformly to $f(z)$, $|f(z)-f^{(n)}(z)| \le 2 |z|^{n+1}$~\cite{simon}. While we will not use the Wall continued fraction expression -- it does not give the correct RP resonances -- rather, we will go directly to $\Phi_n(z)$. We nevertheless list it because later on we will get a different continued fraction expression (the Jacobi one) which will give the correct RP resonances.

\subsection{Explicit solution for $\alpha_k$ and OPUC}

Starting with our $f_0(z)$ (\ref{eq:f}) we use the forward iteration (\ref{eq:ffor}). Important thing to note is that if $f_k$ is a rational function of degree $m$, then also $f_{k+1}$ is a rational function of degree at most~\footnote{At first sight it would seem that the degree will decrease by $1$ due to the $1/z$ prefactor, however, this is not the case because the numerator has a zero at $z=0$ due to $f_k(0)=\alpha_k$. The degree will drop by one only if $f_k$ is what is called a finite Blaschke product~\cite{simon}, i.e., the Schur iteration terminates because we have only a finite number of $\alpha_k$ due to some $\alpha_m \in \partial \mathbbm{D}$ terminating the sequence (\ref{eq:fk}).} $m$. 

On a technical level this is the crucial property that enables exact results -- closed expressions for $\alpha_k$ and $\Phi_n(z)$. While we are treating the lowest non-trivial case with $m=1$, one could also get solvable models starting with a Schur function (or the measure) that is a rational function of some higher degree $m>1$.

In our degree $m=1$ case one can check that all Schur iterates have the form $f_k(z) = -A/(B_k - B_{k-1} z)$, with a 3-term recursion for $B_k$ solvable by an exponential ansatz, see Appendix~\ref{app:Bn}. Rather than by $A$ and $R$ we parametrize the solution by two parameters that have a clear mathematical and physical significance: one is the RP resonance $\lambda$ (\ref{eq:lam}) and the other the asymptotic modulus $\mu$ of eigenvalues $\Lambda_j$ of the truncated propagator $U_N$. Parameter $\mu$ is, in fact, also equal to the decay rate of \V coefficients, $\mu = \lim_{k\to\infty} \alpha_{k+1}/\alpha_k$. Once we get $B_k$, \V coefficients are simply $\alpha_k=f_k(0)=-A/B_k$, which evaluates to
\begin{equation}
  \alpha_k=-\frac{(1-\mu^2)c}{1-c^2\mu^{2k+2}}\mu^k,\qquad c:=\frac{\mu-\lambda}{1-\mu\lambda}.
  \label{eq:V}
\end{equation}
The initial \V coefficient $\alpha_0$, analogous to $a$ used in Ref.~\cite{CMV} to parameterize purely exponential $\alpha_k=a\cdot\mu^k$, is $\alpha_0=-\frac{(1-\mu^2)c}{1-\mu^2c^2}$. Expressions for $A$ and $R$ and details about all derivations are given in Appendix~\ref{app:Bn}. Specifically, the OPUC can also be obtained and are
\begin{equation}
  \Phi_n(z)=z^n+A_n \sum_{k=0}^{n-1} (\frac{1}{\mu}\mu^{-k}-c \mu^{k})z^k,
  \label{eq:opuc}
\end{equation}
with $A_n:=\frac{c(1-\mu^2)\mu^n}{(1-c\mu)(1-c^2\mu^{2n})}$. Taking $\lambda,\mu \in [-1,1]$, for which $c \in [-1,1]$, spans the whole set of degree-1 \S functions, i.e., all possible systems with exactly one RP resonance. $\Phi_n(z)$ are important because they are exactly~\cite{simon} the characteristic polynomials of a finite truncation $U_n$ of the unitary CMV matrix, $\Phi_n(z)=\det{(z-U_n)}$. Therefore, because one expects that the eigenvalues $\Lambda_j$ of the truncated propagator $U_n$ (in a suitable operator basis) will be equal to the RP resonances $\lambda_j$, one should have $\Lambda_j=\lambda_j$. Similarly as in Ref.~\cite{CMV} for purely exponential $\alpha_k$, also here this is at all not the case! It hold only for $\lambda_1$ when $|\lambda|>|\mu|$ (i.e., in what was called phase I in Ref.~\cite{CMV}). Two phases and the associated phenomenology observed in Ref.~\cite{CMV} is therefore not limited only to $\alpha_k=a\cdot \mu^k$. We also find it for our slightly modified \V coefficients (\ref{eq:V}).
\begin{figure}[t!]
  \centerline{\includegraphics[width=0.85\linewidth]{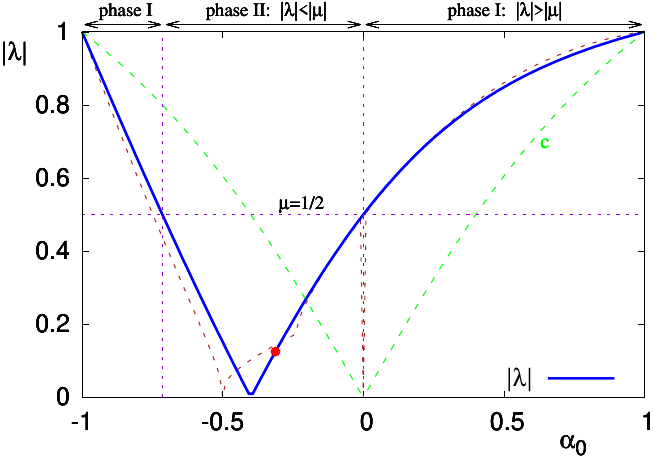}}
  \caption{Analytical dependence of the largest RP resonance $\lambda$ (blue) on the first \V coefficient $\alpha_0$ (\ref{eq:V}) for single-resonance systems with $\mu=\frac{1}{2}$. Red dot is the example with $\lambda=\frac{1}{8}$ used in the text (\ref{eq:ex}), green dashed curve is the value of $c$ (\ref{eq:V}), while the brown one is numerical dependence for a purely exponential \V $\alpha_k=\alpha_0\cdot \mu^k$ from Fig.4 in Ref.~\cite{CMV}.}
    \label{fig:lam}
\end{figure}


To calculate the \S function $D(z):=\lim_{n\to\infty} 1/(\kappa_\infty \Phi_n^\star(z))$ we need the reversed polynomial $\Phi_n^\star(z)$ of $\Phi_n(z)$~\footnote{The reversed polynomial $p^\star_n(z)$ of $p_n(z)=\sum_k c_k z^k$ is a polynomial with reversed coefficients, $p_n^\star(z)=\sum_k c_k^* z^{n-k}$. Note that $\star$ denoted the reversal, whereas $*$ denotes the complex conjugation.}, while normalization $\kappa_\infty$ is in Eq.(\ref{eq:c}). We can also write $\Phi_n^\star(z):=z^n \Phi^*_n(1/z^*)$, and taking the limit $n \to \infty$, we get
\begin{equation}
  \Phi_\infty^\star(z)=\frac{1-\lambda z}{1-\mu z}, \qquad D(z)=\frac{1}{\kappa_\infty \Phi_\infty^\star(z)}.    
\end{equation}
We see that the form of the \S function $D(z)$ is, of course, exactly as predicted by general theorems (Section 7 in Ref.~\cite{simon}, Appendix~\ref{app:cmv}): the inverse of the convergence radius of $D^{-1}$ is equal to $\mu$, the asymptotic decay rate of $\alpha_k$, whereas the inverse of the convergence radius of $D$ is $\lambda$ and is equal to the asymptotic decay of $C(t)$. $D(z)$ has a pole at $1/\lambda$ -- the decay rate of correlations, and a zero at $1/\mu$ -- the decay rate of $\alpha_k$. However, the path to this result from $\Phi_n^\star(z)$ of finite degree is instructive. One has to drop a term that is for $|\lambda|<|\mu|$ (in what is called a phase II in Ref.~\cite{CMV}) divergent.

\subsubsection{Numerical example}

Let us in the following take a concrete example so that we can be more explicit, also illustrating results with plots. We choose
\begin{equation}
  \mu=\frac{1}{2},\qquad \lambda=\frac{1}{8},
  \label{eq:ex}
\end{equation}
for which $A=\frac{5}{7}$ and $R=\frac{16}{7}$ are simple rationals (\ref{eq:A}). Importantly, as we shall see, we are in phase II in which $|\lambda|<|\mu|$, where one has to be careful about divergences in OPUC. The \C function $F(z)$ (\ref{eq:F}) is
\begin{equation}
  F=1-\frac{5z}{8-z},\qquad C(t)=-\frac{5}{2}\left( \frac{1}{8}\right)^t.
\end{equation}
We can see a simple pole of $F(z)$ at its convergence radius $R_{\rm F}=8$. \V coefficients (\ref{eq:V}) are
\begin{equation}
  \alpha_k=-\frac{3}{10} \left(\frac{1}{2}\right)^k \frac{1}{1-\frac{1}{25\cdot 4^k}}=-\frac{5}{16}\frac{24}{25-4^k} \left( \frac{1}{2}\right)^k,
  \label{eq:alphak}
\end{equation}
specifically, the first one is $\alpha_0=-\frac{5}{16}$. They are exponentially close to a purely exponentially decaying $\alpha_k=a\cdot \mu^k$ studied in Ref.~\cite{CMV} (for parameters $a=\alpha_0=-\frac{5}{16}, \mu=\frac{1}{2}$). Note that a tiny exponentially small relative difference $\frac{1}{25\cdot 4^k}$ between (\ref{eq:alphak}) and that pure exponential form causes the system to have a single RP resonance instead of infinitely many for the latter case.

\begin{figure}[t!]
  \centerline{\includegraphics[width=0.65\linewidth]{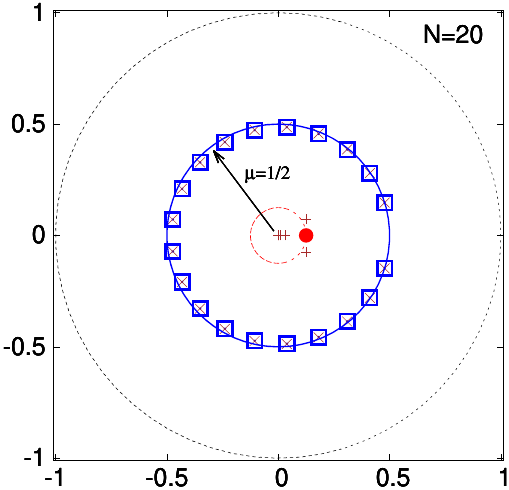}}
  \caption{Eigenvalues $\Lambda_j$ of the truncated matrix $U_N$, i.e., zeroes of $\Phi_N(z)$, converge for large $N$ towards the circle with radius $\mu=\frac{1}{2}$ (blue circle) both for our \V coefficients (\ref{eq:V}) with single RP resonance (blue squares) as well as for purely exponential $\alpha_k=-\frac{5}{16}\mu^k$ (brown crosses). Red point is the single RP resonance at $\lambda=\frac{1}{8}$ (red dashed circle has radius $\frac{1}{8}$), while brown pluses are resonances for the exponential $\alpha_k$.}
    \label{fig:spek}
\end{figure}

In Fig.~\ref{fig:spek} we plot full analytical dependence of the single RP resonance $\lambda$ on $\alpha_0$ (\ref{eq:V}), i.e., fixing $\mu=\frac{1}{2}$ we vary $\lambda \in (-1,1)$ (the red point is the specific example with $\alpha_0=-\frac{5}{16}$). There are two phases which, as we shall see, differ in properties of $\Phi_n(z)$ and in particular in its largest zero $\Lambda_1$. In phase I one has $|\lambda_1|>|\mu|$ and $\lim_{n \to \infty}\Lambda_1=\lambda_1$, whereas in phase II $|\lambda_1|<|\mu|$ and $\lim_{n \to \infty}\Lambda_1=\mu > \lambda_1$. We can see that the difference between $\lambda_1$ in our solvable single-RP resonance case is very close to the one for $\alpha_k=a\cdot \mu^k$ (dashed brown curve); the difference is larger parts of phase II (around $\alpha_0=-1/2$) where for the exponential $\alpha_k$ one gets a collision between the two largest $\lambda_1$ and $\lambda_2$, see Ref.~\cite{CMV}. Therefore, as long as the leading RP resonance is isolated from the rest, i.e., one does not have $|\lambda_1|-|\lambda_2| \ll 1$, our solvable single RP resonance system might describe $\lambda_1$ well in more generic systems.

{\em OPUC.--}
Let us write out the OPUC $\Phi_N(z)$ -- we will be specifically interested in their zeroes which are equal to the eigenvalues of the truncated propagator $U_N$ -- and then use them to also independently derive the \C and the \S functions. This will be instructive as it will enable us to understand why in phase II, where $|\lambda| < |\mu|$, the leading eigenvalue $\Lambda_1$ is not equal to $\lambda$.

$\Phi_n(z)$ and the 2nd kind polynomials $\Psi_n(z)$ (obtained for \V coefficients $-\alpha_k$, ie., for the Schur function $-f(z)$) evaluate (\ref{eq:opuc}) for our example to
\begin{eqnarray}
  \Phi_n(z)&=&z^n+ \frac{3}{2}\sum_{k=0}^{n-1}\frac{25\cdot 4^k-5}{25\cdot 4^n-4} 2^{n-k-1} z^k,\nonumber \\
  \Psi_n(z)&=&z^n-\sum_{k=0}^{n-1} \frac{25\cdot 4^k+5}{25\cdot 4^n-4} 2^{n-k-1} z^k.
  \label{eq:opuc2}
\end{eqnarray}
Summing up two geometric series, each polynomial can be written as a sum of 3 terms (and not of $n$). Full expression is in Eq.~(\ref{eq:full}), here we just focus on the behavior of zeroes $\Lambda_j$ of $\Phi_n(z)$ for large $n$. The leading decisive part of the numerator of $\Phi_n(z)$ is $(1-8z)z^n+b 2^{-n}$ ($b$ is a fixed number), which in $z=\Lambda_j$ has to evaluate to zero. We can now see where the problem lies. As $n \to \infty$ all zeroes of $\Phi_j(z)$ go towards~\footnote{For $|z|<1/2$ and $n \to \infty$ one can neglect $z^n$ relative to $b 2^{-n}$, and therefore there are no zeroes, while for $|z|>1/2$ one can neglect $b 2^{-n}$, again concluding there are no roots in region $|z|>1/2$.} $|\Lambda_j| =\mu=\frac{1}{2}$, rather than to the correct RP resonance $\lambda=\frac{1}{8}$. We remind that a general Theorem (e.g., Thm.9.4.10 in Ref.~\cite{golinski}) guarantees that all but a finite number of zeroes goes towards $|z|\to \mu$, here, in phase II., all go to the circle with radius $\mu$. Note that if one would neglect a seemingly small $b 2^{-n}$ one would get the correct resonance $1/8$. However, zeroes of $z^n(1-8z)$ are badly conditioned -- small perturbation $\epsilon$ can in the limit $n \to \infty$ cause a large change in the zeroes. Specifically, one can show that if $\epsilon$ would be held fixed the zeroes would converge to the unit circle, whereas in our case of $\epsilon=b 2^{-n}$, which itself exponentially decreases as $n \to \infty$, the zeroes go towards the rate of this exponential decrease, that is $|\Lambda_j| \to \frac{1}{2}$. The root-cause of this root instability lies in the diverging degeneracy caused by the $z^n$, which under perturbation results in a ring of nondegenerate eigenvalues equidistantly on a circle, in line with a degenerate perturbation theory (Puiseux series~\cite{kato}). In Fig.~\ref{fig:spek} we illustrate all this with numerical results for our example. Taking $N=20$ we calculate all the zeroes of $\Phi_N(z)$, i.e., eigenvalues of the truncated matrix $U_N$, observing that they are indeed very close to the circle with radius $\mu$. We also show numerically calculated RP resonances (brown pluses, Table~\ref{tab:num}) for the case of exponential $\alpha_k$ (the leading $\lambda_j$ forms a complex pair of slightly larger magnitude than $\frac{1}{8}$, see also Fig.~\ref{fig:lam}). We will explain how to calculate those resonances in the following section and derive their exact asymptotic form.

{\em \C function.--}
Let us have a look at why in phase II a finite $n$ approximation of the \C and the \S function also fails to give the correct convergence radius. Because $F(z)$ is directly related to $C(t)$ and the resolvent (\ref{eq:R}), its study will in fact more directly connect the failure to the observable physics. They are defined~\cite{simon,golinski} in terms of reversed polynomials (a.k.a. \S duals),
\begin{equation}
  F(z)=\lim_{n \to \infty} \frac{\Psi_n^\star(z)}{\Phi_n^\star(z)},\qquad D(z)=\lim_{n\to \infty}\frac{1}{\kappa_\infty \Phi_n^\star(z)}.
\end{equation}
While we could work with the exact OPUC, let us for clarity just use the leading order expression for their coefficients, neglecting in Eq.~(\ref{eq:opuc2}) $5$ and $4$ in the numerator and denominator, respectively. Reversing the order of coefficients to get the reversed polynomials, one gets very simple series
\begin{eqnarray}
  \Phi_n^\star(z) &\approx& 1 + \frac{3}{4}\sum_{k=1}^n \left( \frac{z}{2}\right)^k=1+\frac{3}{4}\frac{z [1-(\frac{z}{2})^n]}{2-z} \\
  \Psi_n^\star(z) &\approx& 1 - \frac{1}{2}\sum_{k=1}^n \left( \frac{z}{2}\right)^k=1-\frac{1}{2}\frac{z[1-(\frac{z}{2})^n]}{2-z}.
\end{eqnarray}
We can see that the expressions on the RHS are formally divergent for $|z|>2$ and $n \to \infty$ (i.e., $|z|>1/\mu$). However, it is exactly those two terms $(z/2)^n$ that we have to drop in order to recover the correct \C and \S functions. Indeed, neglecting those ``infinities'' we get the correct $F(z)=1-5z/(8-z)$. The smallest zero of $\Phi_n^\star(z)$ is equal to the convergence radius of a finite-$n$ approximation if $F(z)$ and $D(z)$, and should be $R_R=8$ according to $\lambda=1/8$. If we neglect the $(z/2)^n$ in the numerator we get $\Phi_{\infty}^\star(z)=(8-z)/(8z-4)$, which indeed has zero at the correct $z=8$. However, formally that term is not negligible for $|z|>2$ and taking the full expression at face value one can show that for $n \to \infty$ the zeroes of $\Phi_n^\star$ approach the circle with radius $2$ from above. Whereas in $\Phi_n(z)$ a small perturbation was causing the problem, in the reversed polynomial this becomes a divergent term with the largest power. Where does it come from?
\begin{figure}[t!]
  \centerline{\includegraphics[width=0.8\linewidth]{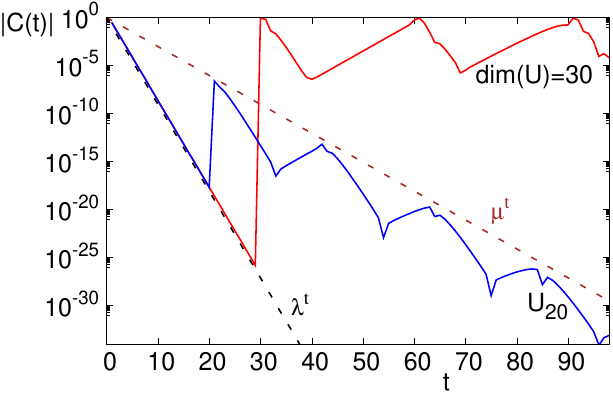}}
  \caption{Correlation functions calculated with finite matrices in the reflective phase II with single RP resonance for $\mu=\frac{1}{2}$ and $\lambda=\frac{1}{8}$. Using the non-normal truncated $U_N$ the resulting $C(t)=\bracket{0}{U_N^t}{0}$ (blue curve) decays as $\lambda^t$ for $t < N$, while afterwards finite-size effects cause the decay $\sim \mu^t$. Using a finite-size unitary $U$ (red curve) there is on average no decay for $t>N$. Those finite-size effects are responsible for unphysical infinities in $\Phi_N(z)$ and in the corresponding resolvent.}
    \label{fig:Ct}
\end{figure}
Because $\Phi_n(z)$ is the characteristic polynomial of the truncated $U_N$ it is worthwhile to have a look at the properties of $U_N$. For instance, the resolvent $R(z)=\bracket{0}{(\1-zU)^{-1}}{0}$ can be approximated by $R(z)\approx \bracket{0}{(\1-zU_N)^{-1}}{0}$, which upon expanding will involve $\bracket{0}{U_N^t}{0}$ -- the correlation function calculated with the truncated $U_N$. Provided $t$ is small enough so that the boundaries of a finite non-unitary $U_N$ are not yet important this should be equal to the exact $C(t)$. In Fig.~\ref{fig:Ct} we see numerical results for our explicit example, showing that this is indeed the case for $t<N$. For $t>N$ though, finite-size effects are apparently important and the overall decay of $C(t)$ is $\sim \mu^t$. Even stronger are effects if one uses a finite unitary $U$ (simply using a finite number of \V coefficients). In that case (red curve) $C(t)$ on average does not decay at all for $t>N$. This strong recurrences are specific to phase II; in phase I they are absent (see Ref.~\cite{CMV}). Observe that both behaviors for $t \to \infty$ at fixed matrix size are in-line with the largest eigenvalue of those matrices -- for non-unitary $U_N$ it is $\mu$ (Fig.~\ref{fig:spek}), for unitary $U$ it is $1$. We can now understand infinities popping-up when working with finite matrix $U_N$, i.e., OPUC $\Phi_N(z)$: the resolvent is formally divergent because of diverging $z^t$ terms for $t>N$, which is also reflected in diverging terms present in $\Phi_N^\star(z)$. 

We can see that the phase II is marred by strong recurrences in the dynamics. That is why we also call it a reflecting phase. This could be an identifying feature that could help to find such cases in systems with dynamics given by microscopic rules, like local Hamiltonians or local quantum gates. We remark that a discontinuous jumps, rather reminiscent of what is seen in Fig.~\ref{fig:Ct}, have been observed in e.g. random circuits~\cite{PRX,jas22}, deterministic Floquet systems~\cite{floq}. In those situations odd relaxation could be explained by either pseudospectra, see e.g.~\cite{boombust}, or explicit statistical models describing average dynamics~\cite{cheryne0,cheryne}.

The question is, what's the cure if one nevertheless wants to work with finite matrices? Roughly speaking, in phase II \V coefficients decay ``too slow'' ($|\mu|>|\lambda|$) compared to $C(t)$ and so truncation in the CMV basis is too drastic. Instead, one has to work in a basis that is atunned to the faster decay of $C(t)$.



\section{Obtaining all RP resonances from the truncated propagator}

We start by acknowledging that the non-normality of relaxation is inherent, at least if we want to have a compact finite-dimensional description of it (like with $U_N$). Writing an infinite dimensional unitary $U$ in the 5-diagonal CMV form one uses an orthogonal basis formed from $U^t\ket{0}$ and $U^{-t}\ket{0}$, which is nice, but the non-normality eventually shows in the bad conditioning of the truncated $U_N$, especially in phase II. An alternative is to pick a non-orthogonal basis in which we write $U$, resulting in a ``well behaved'' tridiagonal $T$, where the bad-conditioning is hidden in the construction of a biorthogonal basis set.

\subsection{Tridiagonal form of propagator}

One can transform any in general non-normal $U_N$ to a tridiagonal matrix $T$ by a biorthogonal (aka two-sided or non-symmetric) Lanczos procedure~\cite{Saad} which executes the transformation,
\begin{equation}
  T_n=W^\dagger U_N V,
  \label{eq:t}
\end{equation}
where in the columns of $W$ are basis vectors $w_k$, in the $k-$th column of $V$ basis vectors $v_k$, satisfying biorthogonality $\braket{w_j}{v_k}=\delta_{j,k}$, i.e. $W^\dagger V=\1_{n \times n}$. Importantly, in practice the diagonal and off-diagonal matrix elements of $T_n$ will decay fast for CMV unitaries with decaying $\alpha_k$ and it will suffice to take the size $n$ of the biorthonormal bases to be (much) less than the size $N$ of $U_N$. In that case the matrices $V$ and $W$ is rectangular of size $N \times n$, so that the resulting $T_n$ is a square matrix of size $n \times n$, whereas $U_N$ (or~\footnote{Provided $n \ll N$ the boundary difference between the unitary $U$ and the non-unitary $U_N$ does not matter.} $U$) is a square matrix of size $N \times N$.

Let us pause for a moment to contrast this to a CMV transformation. In the CMV construction one performs a unitary similarity transformation, $V^{\dagger}UV$, i.e., a change to a new orthogonal basis (the new basis is biorthonormal because $V^{-1}=V^\dagger$), in which an arbitrary $U$ has a 5-diagonal CMV form. In our case, however, we do a non-unitary transformation where one has two in general non-orthogonal bases $v_k$ and $w_k$ which though are mutually orthogonal, i.e., are dual bases.

Observe that we have a rather funny play with non-normality. An infinite CMV $U$ is unitary, whereas its finite-size truncation $U_N$ is not, so they have different eigenvalues. If we would have $n=N$ the transformation (\ref{eq:t}) would be a similarity transformation $T_N=W^\dagger U_N V$ ($W^\dagger=V^{-1}$) which preserves the spectrum, and eigenvalues of $T_N$ would be of no more help than those of $U_N$. However, as we shall see, the algorithm constructing the transformation will always terminate at $n<N$, either because we are dealing with a system having a finite number of RP resonances, or because of finite numerical precision. We are therefore doing not just a basis transformation but also a projection. And that is the reason why the eigenvalues $\lambda_j$ of $T_n$ will be the correct RP resonances, whereas eigenvalues $\Lambda_j$ of $U_N$ are in general not.

Because of biorthogonality $W^\dagger V=\1$ one has $\bracket{0}{T^t}{0}=\bracket{0}{W^\dagger U^t V}{0}=\bracket{w_1}{U^t}{v_1}=\bracket{0}{U^t}{0}=C(t)$, provided we pick the starting vectors for the biorthogonal Lanczos algorithm by which we construct the transformation as $\ket{v_1}=\ket{w_1}=\ket{0}$. Namely, the algorithm works by iterating a 3-term recursion, starting with $v_1$ and $w_1$, and building successive $v_{k+1}$ from $U_N\ket{v_k}$, and $w_{k+1}$ from $U_N^\dagger \ket{w_k}$, requiring biorthogonality $\braket{w_{k+1}}{v_{k+1}}=1$ (rather than orthogonality of $v_{k+1}$, or of $w_{k+1}$), see Appendix~\ref{app:Lanczos} for details. Doing such a transformation on $U_N$ we end up with a tridiagonal matrix~\footnote{Note the standard index convention we use: in CMV matrices $\alpha_k$ starts with $k=0$, whereas in $T_n$ coefficients index $k$ starts with $k=1$.},
\begin{equation}
T_n = \begin{bmatrix}
d_1 & c_1 & 0 & \cdots & 0 \\
b_1 & d_2 & c_2 & \ddots & \vdots \\
0 & b_2 & d_3 & \ddots & 0  \\
\vdots & \ddots & \ddots & \ddots & c_{n-1} \\
0 & \cdots & 0& b_{n-1} & d_n
\end{bmatrix},
\qquad
\omega_k := b_k \cdot c_k.
\label{eq:Tn}
\end{equation}
The choice of the termination size $n$ is in principle arbitrary, with a caveat that such $T_n$ represents the action of $U_N$ correctly only on the subspace spanned by $\{v_1,v_2,\ldots,v_{n}\}$. However, if at some step we get a binormalization $\omega_{m+1}=0$ the algorithm has to stop and we end up with finite $n=m+1$ dimensional matrix. As we shall see, this is in fact exactly what happens if one has a system with a finite number $m$ of RP resonances.

For our class of $U$ that depend on real \V coefficients (\ref{eq:V}) $T_n$ can be chosen to be real, and therefore $b_j=\sqrt{|\omega_j|}$ and $c_j=\pm \sqrt{|\omega_j|}$ (the sign is equal to the sign of $\omega_k$). The explicit form of $\omega_j$ and $d_j$ in terms of $\alpha_k$ gets complicated quickly, the first few elements are
\begin{equation}
d_1 = \alpha_0, \quad \omega_1 = \alpha_1 \rho_0^2,\quad
d_2 = -\alpha_0^* \alpha_1 + \dfrac{\rho_1^2}{\alpha_1^2}\,\alpha_2.
\end{equation}
Coming from the orthogonal polynomial side, which we shall explain in short, are also expressions for coefficients of $T_n$ in terms of determinants of Hankel matrices~\cite{Gautschi,Chihara}. Let us define a Hankel matrix made out of correlations $C_t:=C(t)$,
\begin{equation}
H_n :=
\begin{bmatrix}
C_0 & C_1 & C_2 & \cdots & C_{n-1} \\
C_1 & C_2 & \cdots & \cdots & C_{n} \\
C_2 & \cdots & \cdots & \cdots & C_{n+1} \\
 \vdots & \vdots & \vdots & \vdots & \vdots \\
C_{n-1} & \cdots & \cdots & \cdots & C_{2n-2}
\end{bmatrix}_{\!n},
\label{eq:Hn}
\end{equation}
and its last-column modification $\tilde{H}_n$,
\begin{equation}
\tilde{H}_n := 
\begin{bmatrix}
C_0 & \cdots & C_{n-2} & C_n \\
C_1 &  & \vdots & \vdots \\
\vdots &  & \vdots & \vdots \\
C_{n-1} & \cdots & C_{2n-3} & C_{2n-1}
\end{bmatrix}_{\!n},
\end{equation}
where the only difference compared to $H_n$ is in the last column, where the index of $C_t$ increases by $2$ (rather than $1$) compared to the 2nd-last column (the subscript $n$ indicates matrix size). In terms of those coefficients are ($\det{H_0}:=1, \det{\tilde{H}_0}:=0$)
\begin{equation}
d_k = \frac{\det{\tilde{H}_k}}{\det{H_k}} - \frac{\det{\tilde{H}_{k-1}}}{\det{H_{k-1}}},\qquad \omega_k=\frac{\det{H_{k-1}}\det{H_{k+1}}}{(\det{H_k})^2}.
\end{equation}
$\det{H_n}$ can be expressed~\footnote{Those familiar with CMV matrices will recognize certain similarity with OPUC normalization $\kappa_n$ which is expressed in terms of a product of $\rho_k^2$.} also explicitly in terms of $\omega_k$ as $\det{H_{n}}=\omega_1^{n-1} \omega_2^{n-2}\cdots \omega_{n-2}^2\omega_{n-1}$. The condition for a finite number $m$ of RP resonances mentioned before reads as $\det{H_{m+2}}=0$.

For our single-RP resonance systems, for which $C(t)$ is given by Eq.~(\ref{eq:Ct}), we easily calculate $\det{H_1}=1$ and $\det{H_2}=C_2-C_1^2=-A\lambda^2/(1-A)^2$, while $\det{H_{k \ge 3}}=0$, giving $\omega_1=\det{H_2}$ and $\omega_2=0$. Similarly, $\det{\tilde{H}_1}=C_1$ and $\det{\tilde{H}_2}=C_3-C_2C_1=-A\lambda^3/(1-A)^2$. Whereas in the CMV basis $U$ corresponding to a single RP resonance system needed an infinite number of $\alpha_k$ to be specified, in the binormal basis in which $U$ becomes a tridiagonal $T_n$ there are only three parameters, $d_1=-A\frac{\lambda}{1-A}$, $d_2=\frac{\lambda}{1-A}$ and $\omega_1=-A\frac{\lambda^3}{(1-A)^2}$, with $T_2$ being a $2\times 2$ matrix,
\begin{equation}
  T_2=\frac{\lambda}{1-A} \begin{pmatrix}
    -A & -\sqrt{A} \\
    \sqrt{A} & 1
  \end{pmatrix}.
  \label{eq:T2}
\end{equation}

The 5-diagonal CMV $U$ is compact if one has a finite number of nonzero $\alpha_k$, while the tridiagonal $T_n$ is nice if one has a finite number of RP resonances.

\subsection{Finite approximants}

Let us take a step back and consider a general tridiagonal $T_n$, in principle infinite dimensional so we will for a moment drop the size index $n$. Because $\bracket{0}{T^t}{0}=\bracket{0}{U^t}{0}$ we can express the resolvent $R(z)$ (\ref{eq:R}) also in terms of $T$,
\begin{equation}
R(z) =  \langle 0 | (1 - zT)^{-1} | 0 \rangle =1+\sum_{k=1}^\infty z^k \bracket{0}{T^k}{0}= \frac{1 + F(z)}{2}.
\end{equation}
Because the leading RP resonance is equal to the inverse convergence radius of $F(z)$ we are looking for singularities in $R(z)$. Similarly as $F(z)$ is expressed in terms of OPUC polynomials associated with $U_N$, we can also express $R(z)$ in terms of orthogonal polynomials associated with $T_N$.

The above resolvent can be expressed in terms of matrix elements as a continued fraction (called the Jacobi continued fraction)~\cite{Krattenthaler,Gautschi},
\begin{equation}
R(z) =
\frac{1}{1 - d_1 z
- \dfrac{\omega_1 z^2}{1 - d_2 z
- \dfrac{\omega_2 z^2}{1 - d_3 z
  - \dfrac{\omega_3 z^2}{\dots}}}}.
\label{eq:cf}
\end{equation}
We note that various continued fraction approaches have a long history in physics~\cite{Muller,Forster}. More recently Krylov-type methods that use Lanczos algorithm to construct a tridiagonal generator representation have gained on popularity~\cite{dimarsky}. For unitary propagator the standard Lanczos procedure would not result in a tridiagonal matrix, see however Ref.~\cite{sahu23} that does use the non-symmetric Lanczos. The results in those works though are qualitatively very different than ours -- their matrix elements grow in size along diagonals, whereas in our case the matrix elements of $T_n$ decay along diagonals.

To get a rational approximation to $R(z)$ in terms of polynomials of degree $n$ we take an $n-$th approximant of the continued fraction obtained by using the first $n$ coefficients $d_{k=1,\ldots,n}$, formally setting $\omega_n=0$ in Eq.~(\ref{eq:cf}) to remove the subsequent terms. Such $R_n(z)$ is a rational function,
\begin{equation}
  R_n(z)=\frac{Q_n^\star(z)}{P_n^\star(z)},\qquad R(z)=\lim_{n \to \infty}{R_n(z)},
\end{equation}
where $P_n^\star$ (and $Q_n^\star$) are reversed orthogonal polynomials associated with $T_n$, satisfying recursion $Y_{n+1}=(1-d_{n+1})Y_n-\omega_n z^2 Y_{n-1}$, with starting $Q_0^\star=0, Q_1^\star=1$, and $P_0^\star=1,P_1^\star=1-d_1 z$. They can be written also directly as $P_n^\star(z)=\det{(\1-z T_n)}$ and $Q_n^\star=\det{(\1-z T_n^{(1)})}$, where $T_n^{(1)}$ of size $n-1$ is obtained from $T_n$ by dropping the 1st column and the 1st row. Note that $T_n$ is simply an upper-left $n\times n$ block of an infinite dimensional $T$ (a truncated $T$), similarly as $U_N$ is a block of $U$. The smallest zero $z_1$ of $P_n^\star(z)$ will be for $n \to \infty$ equal to the convergence radius of $R(z)$ and therefore of $F(z)$, and in turn to the asymptotic decay rate of $C(t)$ as $|\lambda|=1/|z_1|$. There is also a more direct way without involving the inverse $1/z_1$ by using the non-reversed polynomials.

Ordinary (non-reversed) polynomials are denoted by $P_n(z)$ and $Q_n(z)$. They satisfy the recursion~\cite{Gautschi}
\begin{equation}
  y_{n+1}=(z-d_{n+1})y_n-\omega_n y_{n-1},
\end{equation}
starting with $P_0=1, P_1=z-d_1$, and $Q_0=0, Q_1=1$ ($y_n$ can be either $P_n$ or $Q_n$). The recursion can be also expressed in terms of $2 \times 2$ transfer matrices as
\begin{equation}
  \begin{bmatrix}
    P_n & P_{n-1} \\
    Q_n & Q_{n-1}
  \end{bmatrix}\!=\!\begin{bmatrix}
    z-d_1 & 1\\
    -\omega_0 & 0
  \end{bmatrix} \! \begin{bmatrix}
    z-d_2 & 1\\
    -\omega_1 & 0
  \end{bmatrix}\cdots
  \begin{bmatrix}
    z-d_n & 1\\
    -\omega_{n-1} & 0
  \end{bmatrix},
  \label{eq:trans}
\end{equation}
with the starting $\omega_0=1$. They give a finite approximant of the (reversed) resolvent $\tilde{R}(z):=\bracket{0}{(z-T)^{-1}}{0}$,
\begin{equation}
  \tilde{R}(z):=\bracket{0}{(z-T)^{-1}}{0}=\lim_{n \to \infty} \frac{Q_n(z)}{P_n(z)}.
\end{equation}
Singularities are now at zeroes of $P_n(z)$ (equal to $1/z_j^*$ if $P_n^\star(z_j)=0$), and the zeroes of $P_n(z)$ are exactly equal to RP resonances. One also has \begin{equation}
  P_n(z)=\det{(z-T_n)},
\end{equation}
meaning that the zeroes of $P_n(z)$ are equal to the zeroes of the truncated tridiagonal $T_n$. For the tridiagonal $T_n$ polynomials $P_n(z)$ play the same role as OPUC $\Phi_n(z)$ do for the CMV $U_N$. It is therefore not surprising that they can be also expressed in terms of correlations determinants (Ref.~\cite{Gautschi} p.53), however, this time in terms of Hankel rather than Toeplitz ones, 
\begin{equation}
  P_n(z)=\frac{1}{\det{H_n}}\det \begin{bmatrix}
C_0 & C_1 & \cdots & C_{n} \\
C_1 & \cdots & \cdots & \vdots \\
\vdots & \vdots & \vdots &\vdots \\
C_{n-1} & \cdots & \cdots & C_{2n-1} \\
1 & z & \cdots & z^n
  \end{bmatrix}_{\! (n+1)}
  \label{eq:Pn}
\end{equation}

Let us check the above formalism for our single RP resonance systems. Using $T_2$ (\ref{eq:T2}) one easily gets $P_2(z)=z(z-\lambda)$. Eigenvalues of $T_2$ are one at $0$, and the nontrivial one at $\lambda$, which indeed is equal to the RP resonance. The trivial eigenvalue $0$ will always be present in systems with a finite number $m$ of RP resonances provided $n=m+1$; if $n<m+1$, or one has a system with $m = \infty$, that one eigenvalue will be very small and go to zero only when $n \to \infty$. The reason for this zero eigenvalue will become more clear in the next subsection. It comes from treating the trivial correlation at $t=0$, which is always $C(0)=1$, as part of our correlation series. Indeed, for our single RP resonance case we have $C(t)=1$ if $t=0$, and $C(t)=-A\lambda^t/(1-A)$ for $t\ge 1$. The contribution at $t=0$ is formally an exponentially relaxing term with $\lambda=0$ because it decays immediately from $t=0$ to $t=1$.

More nontrivial is situation if one has infinitely many RP resonances. An example that we shall use is the exponential \V coefficients $\alpha_k=-\frac{5}{16}\frac{1}{2^k}$ that we already used in Fig.~\ref{fig:spek}. Starting with a CMV matrix $U$ and using the binormal Lanczos algorithm (Appendix~\ref{app:Lanczos}) we construct a finite $T_n$, stopping at $n$ of our choice. We are in particular interested in how fast the eigenvalues of $T_n$ converge with $n$ to true RP resonances, and along the way also how coefficients $d_k$ and $\omega_k=b_kc_k$ scale as a function of $k$. Numerical data (not shown) indicate that one has $d_k \approx \mu^{2k-3}$, with the error exponentially decreasing with $k$, whereas $\omega_k \sim \mu^{6k-3}$. 
To illustrate a very rapid convergence, for $n=5$, where we get $4$ nontrivial eigenvalues, $\lambda_{1,2,3}$ already agree to all digits listed in Table~\ref{tab:num}, while $\lambda_4$ differs in the 4th last digit. At $n=6$ $\lambda_4$ differs by 1 in the last digit, and for $n=7$ all $\lambda_{1,2,3,4,5}$ are correct to all digits listed in the Table. The methods looks to be very efficient for exponentially decaying $\alpha_k$. This must be contrasted with the analytic continuation used in Ref.~\cite{CMV} to extract RP resonances, for which the approximate resolvent of $U_{N}$ with $N \approx 100$ had to be calculated in order to get less eigenvalues with much smaller precision than here (see Fig.7 in Ref.~\cite{CMV} for data). 

{\em Subleading asymptotic RPs.--}
Because the off-diagonal elements of $T_n$ decay with $k$ faster than the diagonal ones $d_k$, we expect that the asymptotic RP resonances, i.e., small ones with large index $k$, are given by the diagonal elements. Specifically, we conjecture that for $k \gg 1$ and exponential \V coefficients
\begin{equation}
  \lambda_k \approx \frac{1}{\mu} \mu^{2k},
  \label{eq:th}
\end{equation}
regardless of the value of other parameters (like $\alpha_0$, i.e., $\lambda$; higher order correction, though, which scales as $\sim \mu^{4k}$, does depend on other parameters). Sufficiently small RP resonances are all simple powers of $\mu^2$. Often the $k$ does not have to be very large for the above approximation to be good, for instance, for $\mu=1/2$ of our example we can see in Table~\ref{tab:num} that $\lambda_{3,4,5}$ already agree well (agreement is found also for other parameters, including in phase I, see Fig.7 in Ref.~\cite{CMV} for data). We remark that in the Bernoulli shift and in the Baker's map all RP resonances follow an exact geometric progression~\cite{Hasegawa92}.
\begingroup
\squeezetable
\begin{table}[t!]
  \begin{ruledtabular}
  \begin{tabular}{cll}
RP resonance & numerics for $\alpha_k=-\frac{5}{16} \frac{1}{2^k}$ & asymptotic theory \\
\midrule
$\lambda_1$  & $0.12384838+\ii\, 0.07296830$ & $0.5$ \\
$\lambda_2$  &  $0.12384838-\ii\, 0.07296830$  & $0.125$ \\
$\lambda_3$  & $0.030948612$   & $0.03125$ \\
$\lambda_4$  & $0.007812963$   & $0.0078125$\\
$\lambda_5$  & $0.0019531248$ & $0.001953125$ \\
$\lambda_k$  & $\ldots$ & $\mu^{2k-1}$
\end{tabular}
\end{ruledtabular}
  \caption{Comparison of theoretical asymptotic RP resonances (\ref{eq:th}) with numerically calculated $\lambda_k$ (zeroes of $P_n(z)$, or the matrix pencil method) for the exponential \V coefficients (brown pluses in Fig.~\ref{fig:spek}).}
  \label{tab:num}
 \end{table}
\endgroup

With the method presented here and for propagators with exponentially decaying $\alpha_k$ one obtains all RP resonances that are larger than some cutoff governed by the truncation size $\epsilon$ of the floating point precision. Size of $T_n$ needed to get all those RP resonances is rather small. Namely, demanding that the smallest parameter $\omega_k$ is of the order of $\epsilon$ gives a condition $\omega_k \sim \mu^{6k-3} \sim \epsilon$, meaning that the smallest RP resonance that one can get scales as $\lambda_k \sim \epsilon^{1/3}$, i.e., one gets $k \approx \frac{1}{6}\frac{\ln{\epsilon}}{\ln{\mu}}+\frac{1}{2}$ largest resonances. Concretely, for double precision and $\mu=\frac{1}{2}$ this gives $k \approx 8$, i.e., we can get about $8$ resonances larger than $\approx 10^{-5}$ already with $T_9$.

\subsection{Fitting exponential functions: The matrix pencil method}

What we are doing by calculating $T_n$ and the associated polynomial $P_n(z)$, finding its zeroes, is in fact fitting a linear combination of exponentials to correlations,
\begin{equation}
  C(t)=\sum_{k=1}^m g_k \lambda_k^t,
\end{equation}
with weights $g_k$ and sought-for RP resonances $\lambda_k$. If we have access to the correlations data $C(t)$, or can calculate it efficiently from the propagator, we can altogether avoid going through $T_n$ and polynomials $P_n(z)$. Looking at the determinant (\ref{eq:Pn}) an alternative rewriting of the formula is possible. Defining a shifted Hankel matrix $H_n^{(p)}$ in which the Hankel matrix of size $n$ starts in the upper-left corner $[H_n^{(p)}]_{1,1}$ with $C_p$, rather than with $C_0$ like in $H_n=H_n^{(0)}$ (\ref{eq:Hn}), the monic polynomial $P_n(z)$ can be written as $P_n(z)=(-1)^n\det{(H_n^{(1)}-z H_n)}/\det{H_n}$. To see that take the matrix in Eq.~(\ref{eq:Pn}) and subtract from column $k$ column $(k+1)$ multiplied by $z$. Doing that the upper $n \times n$ block becomes exactly $H_n^{(1)}-z H_n$, whereas the bottom row becomes $1,0,\ldots,0$, immediately giving the result. Looking at this new expression for $P_n(z)$ we can however re-interpret it as a generalized eigenvalue problem for matrices $H_n^{(1)}$ and $H_n$.

One further simplification is possible. In $P_n(z)$ we always had an additional trivial zero at $z=0$ due to the inclusion of the zero-time correlations $C_0=1$. Remedy for that is now obvious, we just have to shift Hankel matrices by one index so that we start with $C_1$ rather than with $C_0$ in the upper-left corner (\ref{eq:Hn}). Therefore, to get all nontrivial (non-zero) RP resonances one has to solve a generalized eigenvalue problem with matrices $H_n^{(2)}$ and $H_n^{(1)}$. Nontrivial RP resonances $\lambda_j$ are solutions of $\det{(H_n^{(2)}-\lambda_j H_n^{(1)})}=0$, i.e., of a generalized eigenvalue equation
\begin{equation}
  H_n^{(2)}x=\lambda_j H_n^{(1)}x.
  \label{eq:pencil}
\end{equation}
In signal processing this is know as the matrix pencil method~\cite{pencil}. It converges equally fast with $n$ as the polynomial method with $P_n(z)$, but avoids having to calculate $T_n$ first. It might also be advantageous from a numerical point of view as the generalized eigenvalue problem is part of the standard numerical linear algebra toolbox~\cite{Golub}.

\section{Conclusion}
Exact solutions, in whatever context or form, have always been useful. While our original motivation was to understand why the truncated CMV propagator does not give the correct Ruelle-Pollicott resonances~\cite{CMV}, the results presented go beyond that. Relying on the OPUC theory we have analysed systems with a single Ruelle-Pollicott resonance, finding the exact form of all such propagators in terms of exponentially decaying \V coefficients. Beyond the specific solvable case, we also predict a universal geometric form of small resonances upon perturbation away from the solvable single-resonance case. 

While the mathematics behind our results is rather simple, for instance, one can view it as a rational deformation of a uniform measure (or of a single nonzero \V coefficient case, i.e., example (ii) on p.85 in Ref.~\cite{simon}, or the shift with an impurity case studied in Ref.~\cite{CMV}, which is obtained for our $\mu=0$), we nevertheless learned a lot. Our bottom-up approach, where we ask ourselves about systems with solvable correlation functions, rather than starting with a solvable Hamiltonian, opens several new directions. An interesting upgrade would be systems with more resonances (rational Schur functions of higher degree), where one could for instance study collisions between them. While we stayed in the domain of abstract unitary propagators in their CMV form, it remains open to find realizations of such dynamics in real microscopic systems. One possibility is certainly the mentioned inhomogeneous transverse field kicked Ising model~\cite{yeh,yeh26}. Particularly interesting would be to study systems in the so-called phase II in which one has strong operator reflections. For unitaries with exponentially decaying \V coefficients the non-symmetric Lanczos method that we propose for obtaining all Ruelle-Pollicott resonances in any phase works exceptionally well. Its performance in real systems remains to be explored.


\section*{Acknowledgments}
I would like to thank Roman Romanov for discussion.
Support by Grants No. J1-70049 and No. N1-0504 from Slovenian Research Agency (ARIS), and the ERC AdG NUMBS (101265221) funded by the European Union, is acknowledged.

\appendix

\section{From Schur function of degree $1$ to OPUC}
\label{app:Bn}

Using the ansatz for Schur iterates $f_k(z)=-A/(B_k-z B_{k-1})$ we get a recursion for $B_k$,
\begin{equation}
  B_{k+1}=\frac{B_k^2-A^2}{B_{k-1}},
\end{equation}
with the initial condition $B_0=R$ and $B_{-1}=1$, resulting in first few iterates $B_1=R^2-A^2$, $B_2=((R^2-A^2)^2-A^2)/R$. Although this looks like a non-linear recurrence relation it can be simplified to a linear one~\footnote{Simplification is a direct consequence of the simple form of Schur iteration (fractional linear transformation).}. Noticing that $B_k^2-B_{k+1}B_{k-1}=A^2$ is independent of $k$, we subtract two such consecutive expressions, getting $B_k(B_k+B_{k+2})-B_{k+1}(B_{k+1}+B_{k-1})=0$. Dividing by $B_k B_{k+1}$ we get an invariant $I$ of the recursion,
\begin{equation}
  I=\frac{B_{k-1}+B_{k+1}}{B_k}.
  \label{eq:I}
\end{equation}
The invariant (evaluated at $k=1$) is in our case $I=(1+R^2-A^2)/R$. We therefore have a linear recursion $B_{k+1}=-B_{k-1}+I B_k$ that can be solved by the standard exponential ansatz $B_k= a\nu_1^k+b\nu_2^k$. We could keep using $A$ and $R$ as two independent parameters in terms if which everything is expressed, however, motivated by physics, and, as we shall see, also by mathematics, we rather choose the RP resonance $\lambda=(1-A)/R$ and the asymptotic ratio of consecutive $B_k$. Namely, because $\alpha_k=-A/B_k$, the asymptotic decay rate of $\alpha_k$, denoted by $\mu$ is equal to $\mu=\lim_{k \to \infty} B_{k}/B_{k+1}$. Therefore, the invariant can be also expressed as $I=\mu+1/\mu$. Using this parametrization of $I$ the two roots of the characteristic equation of the recursion are in fact very simple, they are $\nu_1=\mu$ and $\nu_2=1/\mu$.

Fixing the initial condition of the recursion results in
\begin{equation}
  B_k=\frac{\mu^{-k-1}-c^2 \mu^{k+1}}{1-c^2},
\end{equation}
immediately yielding also the \V coefficients $\alpha_k=-A/B_k$,
\begin{equation}
  \alpha_k=-\frac{(1-\mu^2)c}{1-c^2\mu^2\mu^{2k}}\,\mu^k,
  \label{eqA:a}
\end{equation}
with $c$ being a coefficient that quantifies a correction to a pure exponential decay of $\alpha_k$, and is given by
\begin{equation}
  c:=\frac{\mu-\lambda}{1-\mu\lambda},\quad  \kappa_\infty^2:=\frac{1}{\Vert \Phi_\infty \Vert^2}=1+\frac{(\mu-\lambda)^2}{1-\lambda^2},
  \label{eq:c}
\end{equation}
and we also wrote out normalization parameter $\kappa_\infty$ which is equal to $1/\kappa_\infty^2=\prod_{k=0}^\infty \rho_k^2$. $A$ and $R$ in turn express as
\begin{eqnarray}
  \label{eq:A}
  A&=&\frac{(\mu-\lambda)(1-\mu\lambda)}{(1-\lambda^2)\mu}=\frac{\kappa_\infty^2-1}{c\mu} \\
  R&=&\frac{1-2\mu\lambda+\mu^2}{(1-\lambda^2)\mu}=\frac{\kappa_\infty^2}{\mu}.
\end{eqnarray}

To get OPUC $\Phi_n$ and its reversed $\Phi_n^\star$ one could use the \S recursion,
\begin{eqnarray}
  \Phi_{n+1}&=&z\Phi_n-\alpha_n^* \Phi_n^\star,\\
  \Phi_{n+1}^\star&=& \Phi^\star_n-\alpha_n z \Phi_n, \nonumber
\end{eqnarray}
starting with $\Phi_0=\Phi_0^\star=1$, leading to $\Phi_1=z-\alpha_0^*$, $\Phi_2=z^2-(\alpha_0^*-\alpha_0\alpha_1^*)z-\alpha_1^*$, etc., however, coefficients in terms of $\alpha_k$ get complicated. Instead, we will rely on the simple pure exponential form of moments $C(t)$. Namely, $\Phi_n(z):=\sum_{k=0}^{n} c_k z^k$ is by construction orthogonal to all $z^p$ with $p=0,\ldots,n-1$,
\begin{eqnarray}
  0&=&\braket{z^p}{\Phi_n}=\int_{\partial \mathbbm{D}}\!\!z^{-p} \Phi_n(z) \dmu=\\
  &=& \sum_{k=0}^n c_k \int_{\partial \mathbbm{D}}{\!\!z^{-p+k} \dmu}=\sum_{k=0}^n C(p-k) c_k.\nonumber
\end{eqnarray}
A vector $\mathbf{c}$ of expansion coefficients $c_k$ (for given $n$) is from the kernel of a rectangular $n \times (n+1)$ Toeplitz correlation matrix $C_{i,j}:=C(i-j)$, $C \cdot \mathbf{c}=0$. Because we know $C(t)$ explicitly (\ref{eq:Ct}) this is a system of linear equations for $c_k$~\footnote{Recall that, up to normalization, $\Phi_n(z)$ is also equal to a determinant of the square $C$ obtained by appending a $(n+1)$-th row with elements $1,z,\ldots,z^n$~\cite{simon}.}. Because of its pure exponential decay form, $C(t) \propto \lambda^t$ (for $t \neq 0$), they satisfy the same 3-term recurrence relation as $B_k$ (\ref{eq:I}). One can show that in turn $c_k$ also satisfy the same,
\begin{equation}
  \mu+\frac{1}{\mu}=\frac{c_{k+1}+c_{k-1}}{c_k}.
\end{equation}
The solution of form $c_k=a \mu^k +b \mu^{-k}$ is fixed by ``boundary'' conditions $c_n=1$ (monic polynomial) and $c_0=\Phi_n(0)=-\alpha_{n-1}^*$. For our explicit $\alpha_k$ (\ref{eqA:a}) we get
\begin{eqnarray}
  \Phi_n(z)=z^n+A_n \sum_{k=0}^{n-1} (\frac{1}{\mu}\mu^{-k}-c \mu^{k})z^k,\\
  A_n:=\frac{c(1-\mu^2)\mu^n}{(1-c\mu)(1-c^2\mu^{2n})}. \nonumber
\end{eqnarray}
Two geometric series can be summed up to get,
\begin{equation}
  \Phi_n(z)=z^n+A_n\left[ \frac{(1-c \mu)-z(\mu-c)-a z^n+b z^{n+1}}{(\mu-z)(1-\mu z)}\right],
\end{equation}
with $a:=\mu^{-n}-c\mu^{n+1}$ and $b:=\mu^{-n+1}-c\mu^n$.

The dual orthogonal polynomials in the limit $n \to \infty$, needed for the \C and the \S functions, are
\begin{equation}
  \Phi_\infty^\star(z)=\frac{1-\lambda z}{1-\mu z},\quad \Psi_\infty^\star(z)=\frac{1-\frac{c+\mu}{1+c\mu}z}{1-\mu z}.
  \label{eqA:ps}
\end{equation}
To get the above $\Phi_\infty^\star$ from a finite-$n$ $\Phi_n^\star$ one neglects all $\mu^n$ terms, as well as a term $(\mu z)^n$. Because we are interested in $F(z)$ and $D(z)$ at $|z|$ upto their convergence radius, which is expected to be at $1/|\lambda|$, we need to keep all $z$-dependent terms that are nonzero at those large $z =1/|\lambda|$. If we are in phase I, where $|\lambda|>|\mu|$, i.e., where correlations decay slower than \V, then indeed $(\mu z)^n \to 0$ as $n \to \infty$. However, in phase II, in which $|\lambda|<|\mu|$, the term $(\mu z)^n \sim |\mu/\lambda|^n \to \infty$ -- to get the correct $\Phi^\star_\infty(z)$ (\ref{eqA:ps}) from a finite-$n$ $\Phi_n^\star$ one has to drop this infinity.

In the main text we will look at a specific example in order to be more concrete. We choose $\mu=\frac{1}{2}$ and $\lambda=\frac{1}{8}$ for which all parameters are rational function with low denominators. Namely, we get $c=\frac{2}{5},\kappa_\infty^2=\frac{8}{7}$, and $A=\frac{5}{7}$ and $R=\frac{16}{7}$. The exact expression for $\Phi_n(z)$ is
\begin{equation}
  \Phi_n(z)=\frac{z^n(8z\!-\!1)[2\!-\!4z\!+\!25\!\cdot\! 4^n(z\!-\!2) ]-15\!\cdot\! 2^n(z\!-\!8)}{4[25\cdot 4^n-4](z-2)(2z-1)}.
  \label{eq:full}
\end{equation}

\section{Biorthogonal Lanczos}
\label{app:Lanczos}
A non-normal matrix $U$, for instance a finite truncation $U_N$ of the unitary CMV $U$, can be brought to a tridiagonal form in Eq.~(\ref{eq:Tn}) by the biorthogonal Lanczos algorithm (also called the nonsymmetric, or a two-sided Lanczos), see Ch.6.4 in Ref.~\cite{Saad}, or Ch.10.5.5 in Ref.~\cite{Golub}.

The basic idea is similar as in the standard Lanczos: one builds a basis $v_k$ out of iterates $U^k v_1$, however, while in symmetric Lanczos this basis is orthonormalized, resulting in a tridiagonal matrix for hermitian $U_N$, or in upper Hessenberg for non-hermitian, here we also build a dual basis $w_k$ out of iterates $(U^\dagger)^k w_1$, such that one has biorthogonality $W^\dagger V=\1$ (however $V^\dagger V \neq \1$, and $W^\dagger W \neq \1$, i.e., $v_k$ nor $w_k$ are orthonormal).


The algorithm goes as follows. Pick two orthogonal starting vectors $v_1$ and $w_1$. For our CMV purposes they are the cyclic vectors $\ket{v_1}=\ket{0}$ and $\ket{w_1}=\ket{0}$. Then iterate (using starting $b_0=c_0=0$):
\begin{enumerate}
\item $d_k=\bracket{w_k}{U}{v_k}$
\item $\tilde{v}_{k+1}=(U-d_k) \ket{v_k}-c_{k-1} \ket{v_{k-1}}$\\
  $\tilde{w}_{k+1}=(U^\dagger-d_k^*) \ket{w_k}-b_{k-1}^* \ket{w_{k-1}}$
\item $\omega_k=\braket{\tilde{w}_{k+1}}{\tilde{v}_{k+1}}$. Pick some compatible $b_k$ and $c_k$ such that $b_k c_k=\omega_k$, for instance, $b_k=\sqrt{|\omega_k|}$ and $c_k=\omega_k/b_k$.
\item set $\ket{w_{k+1}}=\ket{\tilde{w}_{k+1}}/c_k^*$, and $\ket{v_{k+1}}=\ket{\tilde{v}_{k+1}}/b_k$.
  \end{enumerate}
In the process one builds a tridiagonal matrix $T_n$ (\ref{eq:Tn}). We see that the algorithm has an issue (a breakdown) if at some point $\omega_k \approx 0$. While such bad conditioning is a numerical drawback of the algorithm~\cite{Golub}, in our case of CMV matrices with exponentially decaying \V coefficients it is a feature -- a signal that we either have a system with a finite number of RP resonances, or that we have exhausted numerical precision and can not calculate any further smaller RP resonances. At that point we stop and output a finite $T_n$.

\section{CMV matrices and OPUC}
\label{app:cmv}

\subsection{CMV form}
Any unitary operator $U$ with a cyclic vector~\footnote{$\ket{0}$ is a cyclic vector if $U^t \ket{0}$, $t \in \mathbbm{Z}$, spans the whole space.} $\ket{0}$ can be written in a 5-diagonal form known as a CMV matrix~\cite{cmv},
\begin{eqnarray}
  U&=&LM,\\
  L&:=&\Theta_0 \oplus \Theta_2 \oplus \Theta_4 \cdots,\quad M:=\1_{1 \times 1}\oplus \Theta_1\oplus \Theta_3\cdots  \nonumber \\
  &&\Theta_k:=\begin{bmatrix}\alpha_k^* & \rho_k \\  \rho_k & -\alpha_k  \end{bmatrix},\qquad \rho_k:=\sqrt{1-|\alpha_k|^2}\nonumber,
  \label{eq:LM}
\end{eqnarray}
where $\alpha_k, k=0,1,\ldots$ are called \V coefficients and uniquely specify $U$. In general such $U$ is an infinite dimensional unitary operator. Truncating it to the upper-left block of size $N$ results in a truncated operator $U_N$ that is non-normal with its eigenvalues being inside the unit disc. Such truncated $U_N$ is closely associated to orthogonal polynomials $P_N(z)$ via $\det{(z-U_N)}=\Phi_N(z)$. An alternative way to obtain a finite matrix is to simply take a finite odd number $n$ of $\alpha_k$ and then ending $M$ with an additional $\1_{1\times 1}$ on the diagonal in order to match dimensions of $L$ and $M$. Such $U$ is unitary and of size $n+1$. The same unitary $U$ of size $n+1$ is obtained also by setting $|\alpha_{n}|=1$ which will split $U$ into a direct sum of the previous finite unitary $U$ of size $n+1$ and the rest. The difference between such finite unitary $U$ and a non-normal $U_N$ of the same size is only in the last column, i.e., $U_N$ is a rank-1 perturbation of a unitary matrix.

\subsection{Measure and OPUC}
The cyclic vector $\ket{0}$ defines correlations $C(t)$,
\begin{equation}
  C(t)=\bracket{0}{U^t}{0}=\braket{z^t}{1}=\int_{\partial \D}{\!\!z^{-t} \dmu(z)},
\end{equation}
and the measure $\dmu$ that generates those $C(t)$ (called moments in the OPUC context). The measure on the unit circle is in our cases of exponential decay of $C(t)$ absolutely continuous and can be expressed as
\begin{equation}
  \dmu(z)=w(\theta){\rm d}\theta, \quad w(\theta)=\frac{1}{2\pi}\Re\!\left[F(\e{\ii \theta})\right],
\end{equation}
with $w(\theta)$ being probability density parametrized by the polar angle $\theta$, and $F(z)$ the \C function. Absence of singularities is guaranteed by the convergence radius $R_{\rm F}$ of the \C function $F(z)$ being larger than $1$, which is according to Thm.7.1.2 in Ref.~\cite{simon} equivalent to $\lim_{t \to \infty} C_t^{1/t}=1/R_{\rm F}<1$.

The polynomials $\Phi_n(z)=\det{(z-U_n)}$ are orthogonal under that measure on the unit circle (OPUC),
\begin{eqnarray}
  &&\int_{\partial \D}{\!\!\Phi^*_m(z) \Phi_n(z) \dmu(z)}= \delta_{m,n}\frac{1}{\kappa_n^2},\\
  &&\int_{\partial \D}{\!\!z^{-k} \Phi_n(z) \dmu(z)}=0,\quad k=0,1,\ldots,n-1.
\end{eqnarray}
The 2nd equation follows from the 1st one: $\Phi_n(z)$ is of degree $n$ and has to be orthogonal to all $\Phi_{k<n}$ (on the unit circle $z^*=1/z$). 

Standard procedure in OPUC theory is (i) to do truncation in the CMV basis, obtaining a non-normal $U_n$, or, alternatively as we do, (ii) one performs a non-unitary similarity transformation to a tridiagonal $T_n$. In (i) one deals with OPUC $\Phi_n(z)$, \V coefficients $\alpha_k$, Toeplitz determinants, Wall continued fractions, etc.. In (ii) one works with polynomials $P_n(z)$, parameters $d_k$ and $\omega_k$, binormal Lanczos procedure, Hankel determinants, and Jacobi continued fractions. In (i) the eigenvalues of $U_n$ are not necessarily equal to the decay rates of moments (RP resonances). In (ii) the eigenvalues of $T_n$ are correct RP resonances, including the subleading ones, and the convergence with $n$ is fast (for e.g. $U$ with on average exponentially decaying \V coefficients $\alpha_k$). Orthogonal polynomials $P_n(z)$ associated with $T_n$ satisfy orthogonality
\begin{equation}
  \int_{\partial \D}{\!\!P_m(z) P_n(z) \dmu(z)}= \delta_{m,n} \Omega_n,\\
\end{equation}
where $\Omega_n=\Pi_{k=1}^n \omega_k$. Note that the only difference compared to OPUC is the absence of complex conjugation in the orthogonality.


\subsection{Asymptotic decay of $C(t)$ and of $\alpha_k$}

Theorem 7.1.2 in Ref.~\cite{simon} proves~\footnote{While we cite book~\cite{simon} for theorems, most of the results can be traced to previous work, see historical notes in Ref.~\cite{simon}.} that $\lim_{t \to \infty}{|C(t)|^{1/t}}=1/R_{\rm F}=1/R_{\rm D}$. Theorem 7.1.3 on the other hand proves that $\lim_{k \to \infty}{|\alpha_k|^{1/k}}=1/R_{\rm D^{-1}}=1/R_{\Phi^\star}$. Focusing on the \S function $D(z)$, we see that zeroes of $D(z)$ determine exponential decay of $\alpha_k$, while poles of $D(z)$ determine exponential decay of $C(t)$. Because zeroes and poles of $D(z)$ are independent, asymptotics of $\alpha_k$ and $C(t)$ can differ.

If $\alpha_k$ decay faster than exponential, i.e., $R_{\rm D^{-1}}=\infty$, that is, $1/D(z)$ is analytic in $\mathbbm{C}$, there are two possibilities for the asymptotic decay of $C(t)$: (i) if $D$ has no poles, i.e., $R_{\rm D}=\infty$, then $C(t))$ also decays asymptotically faster than exponential ($\lim_{t \to \infty}{|C(t)|^{1/t}}=0$); (ii) if $D(z)$ does have a pole, then $C(t)$ decays exponentially. An example of case (ii) is, for instance, the shift with an impurity studied in Ref.~\cite{CMV}, where one has a single nonzero $\alpha_k$, i.e., faster than exponential decay of $\alpha_k$, but exponential decay of $C(t)$, or situation studied in Ref.~\cite{zinchenko} in which exponentially decaying $C(t)$ via RP resonances uniquely determine super-exponentially decaying $\alpha_k \sim \exp{(-k^\gamma)}$ with $\gamma>1$.

If on the other hand $C(t)$ decays faster than exponential, that is $R_{\rm D}=\infty$, then $D(z)$ is analytic (has no poles), and there are again two possibilities: (i) if $D(z)$ has no zeroes then also $\alpha_k$ decay super-exponentially, $\lim_{k \to \infty}{|\alpha_k|^{1/k}}=0$; (ii) $D(z)$ has a zero then as a consequence $\alpha_k$ decay only exponentially. An example of case (ii) is for instance a special case of situation studied here, or in Ref.~\cite{CMV}, where for a particular $\alpha_0$ one has $\lambda=0$ (Gaussian decay of $C(t)$ for so-called Rogers-\S polynomials) despite an exponential $\alpha_k$. 



\end{document}